\documentclass[aps,prc,reprint,superscriptaddress,nofootinbib,floatfix,showkeys]{revtex4-2}

\usepackage{amsmath,amssymb}
\usepackage{graphicx}
\usepackage{xcolor}
\usepackage{booktabs}
\usepackage{multirow}
\usepackage{orcidlink}

\usepackage{hyperref}
\hypersetup{
  colorlinks=true,
  linkcolor=blue,
  citecolor=blue,
  urlcolor=blue,
}

\begin{document}
 
\title{Gaussian-Expansion Analysis of the Resonant $P_{3/2}$ Channel in Neutron--Alpha Scattering}
\author{Lucas~A.~Souza\,\orcidlink{0000-0002-8711-956X}}
\email{lasouza@if.usp.br}
\affiliation{Independent Researcher, Minas Gerais, Brazil}

% add authors
\author{Edson~Otoniel\,\orcidlink{0000-0001-9929-5977}}
\email{edson.otoniel@ufca.edu.br}
\affiliation{Universidade Federal do Cariri, Instituto de Forma\c c\~ao de Educadores,
Brejo Santo, CE, Brazil} 

\begin{abstract}
The resonant \(P_{3/2}\) partial wave of neutron–alpha scattering is investigated using local, energy-independent potentials represented by finite Gaussian expansions. The expansion coefficients are determined by fitting two published phase-shift analyses within the variable-phase formalism. Four-term Gaussian expansions reproduce the respective data sets with circular root-mean-square deviations of \(1.074^\circ\) and \(1.028^\circ\). Despite substantial differences in the reconstructed radial potentials, both interactions exhibit similar low-energy scattering behavior. The response of the phase shifts to localized Gaussian perturbations is enhanced in the resonance region, consistently with the rapid phase evolution indicated by the Wigner–Smith time delay. The normalized energy dependence of this response remains stable under the tested variations in the Gaussian representation and perturbation parameters. The influence of the fitted energy interval on the potential reconstruction is also examined through forward calculations and singular-value analysis. These results demonstrate that Gaussian expansions
provide a useful phenomenological framework for
resonant neutron--alpha scattering, while revealing
a more stable energy-dependent response than
the reconstructed radial potential geometry.
\end{abstract}
 
\maketitle

% =============================================================
%  ABSTRACT
% =============================================================

% =============================================================
%  I.  INTRODUCTION
% =============================================================
\section{Introduction}
\label{sec:introduction} 

Low-energy neutron--alpha ($n+\alpha$) scattering is an
important system for investigating the interaction between
nucleons and light nuclei. In particular, the $P_{3/2}$
partial wave exhibits a pronounced resonance associated
with the unbound ground-state configuration of
${}^{5}\mathrm{He}$. This system has been extensively
investigated through phenomenological and microscopic
approaches \cite{Ali1985,Nollett2007,HoopHale2011},
including no-core shell-model/resonating-group calculations,
chiral nuclear interactions, continuum quantum Monte Carlo,
and nuclear-lattice calculations
\cite{QuaglioniNavratil2008,Kravvaris2020,
FloresNollettPiarulli2025,Elhatisari2025}.
The resonant $P$-wave dynamics have also been investigated
within effective field theory
\cite{BertulaniHammerVanKolck2002,LiLyuJiLong2023}.

Phenomenological local potentials provide a complementary
description of nucleon--nucleus scattering and offer a
convenient framework for investigating the relationship
between the radial interaction and scattering observables.
The reconstruction of such potentials from phase shifts
is a classical inverse-scattering problem
\cite{Bargmann1949,ChadanSabatier1989,MackintoshCooper1998}.
For finite energy intervals, however, different radial
interactions may reproduce similar scattering observables,
as discussed in studies of phase- and on-shell-equivalent
potentials
\cite{Arellano1996,Shirokov2012,PearceSwan1966,
SamsonovStancu2002}.
Previous investigations of the nucleon--alpha interaction
include phenomenological potentials, Gaussian
parametrizations, variable-phase calculations, and
neural-network-based inverse methods
\cite{Satchler1968,Kumar2022Gaussian,Balassa2023,
Kumar2025NucleonAlpha,Awasthi2026}.

Finite Gaussian expansions are particularly convenient
for numerical potential reconstruction because they
provide smooth radial functions with adjustable
coefficients. Combined with the variable-phase method,
they allow both the calculation of scattering phase shifts
and the investigation of their response to localized
variations of the interaction. The latter is of particular
interest in resonant scattering, where rapid phase
evolution can be characterized through the Wigner--Smith
time delay
\cite{Lemes2014,Wigner1955,Smith1960,HoopHale2011}.

In the present work, Gaussian expansions are employed
to reconstruct local, energy-independent potentials for
the resonant $P_{3/2}$ channel of neutron--alpha scattering.
Two independent reconstructions are performed using
the phase-shift analyses of Morgan and Walter
\cite{Morgan1968b} and Hoop and Barschall
\cite{hoop1966}, which cover different energy intervals.
The resulting potentials are compared in terms of
phase-shift reproduction, energy-range dependence, and
sensitivity to localized radial perturbations.
The energy dependence of this sensitivity is examined
in relation to the resonant behavior of the system.
The influence of the Gaussian representation and the
numerical conditioning of the reconstruction are also
investigated.

% =============================================================
%  II.  METHODOLOGY
% =============================================================
\section{Methodology}
\label{sec:methodology}

\subsection{Experimental phase shifts}
\label{sec:method-data}

\begin{figure}[htpb]
  \centering
  \includegraphics[width=\columnwidth]{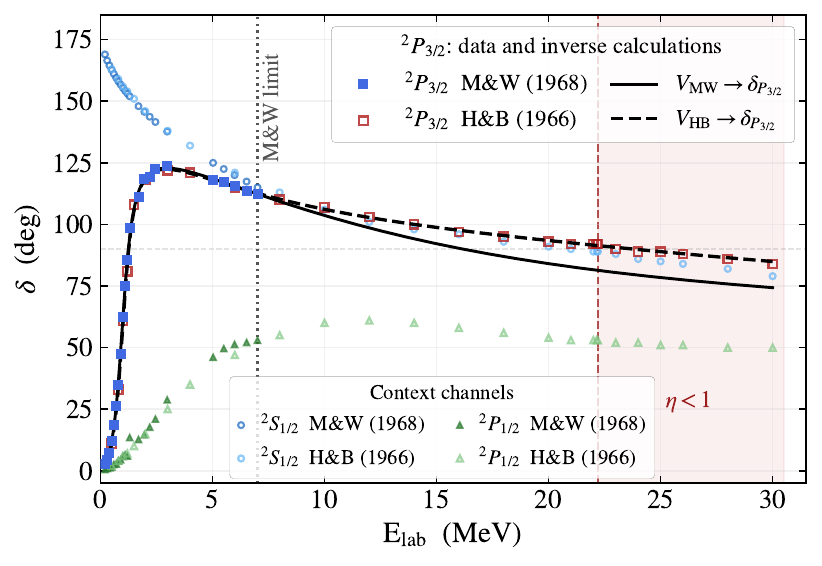}
  \caption{Published $n+{}^{4}\mathrm{He}$ phase shifts from M\&W
  \cite{Morgan1968b} and H\&B \cite{hoop1966}, with $P_{3/2}$ phases
  generated by the two reconstructed potentials (solid black for M\&W,
  dashed black for H\&B). Circles and triangles show the $S_{1/2}$ and
  $P_{1/2}$ context channels. Blue and open red squares show the M\&W
  and H\&B $P_{3/2}$ data. The horizontal guide marks $90^\circ$,
  the dotted vertical line marks the M\&W endpoint at 7.013 MeV, and
  the red shading marks the displayed inelastic region.}
  \label{fig:phase-shifts-context}
\end{figure}

We reconstruct the interaction from published numerical phase-shift
analyses, rather than digitized curves. Morgan--Walter (M\&W) provide 22
$P_{3/2}$ points from their Table~I over
$0.202\le E_{\rm lab}\le7.013$ MeV \cite{Morgan1968b}. The fitted
Hoop--Barschall (H\&B) domain comprises 20 points from their Table~1 over
$0.50\le E_{\rm lab}\le22.20$ MeV \cite{hoop1966}; six additional H\&B
points from 23 to 30 MeV, where the reported inelasticity differs from
unity, were reserved for a phase-only extrapolation test and were not used
in fitting. Published phase branches were retained without adding or
subtracting $180^\circ$. Inverse potentials were reconstructed exclusively
for the $P_{3/2}$ channel, which contains the dominant low-energy
$J^\pi=3/2^-$ resonance of the unbound ${}^{5}\mathrm{He}$ ground-state
configuration; the other partial waves in
Fig.~\ref{fig:phase-shifts-context} provide scattering context only, and
extending the reconstruction to the nonresonant channels is outside the
present scope. The published central values were treated deterministically,
without covariance weighting or uncertainty propagation, so the reported
RMSEs measure phase reproduction and carry no $\chi^2$ interpretation.

\subsection{Gaussian potential and variable-phase method}
\label{sec:method-scattering}

We treat the $P_{3/2}$ channel with a real, local, energy-independent,
channel-specific potential $V_{P_{3/2}}^{\rm equiv}(r)$, abbreviated
below as $V(r)$. It is a local equivalent for this single $lj$ channel,
not a spin-independent central interaction intended to describe the
$P_{3/2}$--$P_{1/2}$ splitting. For $\ell=1$, the reduced radial wave
function obeys
\begin{equation}
 \left[-\frac{\hbar^2}{2\mu}\frac{d^2}{dr^2}
 +\frac{\hbar^2\ell(\ell+1)}{2\mu r^2}+V(r)\right]u_\ell(r)
 =E_{\rm cm}u_\ell(r),
 \label{eq:radial-schrodinger}
\end{equation}
The asymptotic form of $u_\ell(r)$ defines the partial-wave phase shift
$\delta(E)$, and the corresponding elastic $S$-matrix element is
$S(E)=\exp[2i\delta(E)]$. Laboratory energies were converted as
\begin{equation}
 E_{\rm cm}=E_{\rm lab}\frac{m_\alpha}{m_n+m_\alpha},
 \label{eq:lab-to-cm}
\end{equation}
using $\mu=m_nm_\alpha/(m_n+m_\alpha)$,
$m_n=939.56542052$ MeV/$c^2$,
$m_\alpha=3727.379378$ MeV/$c^2$, and
$\hbar c=197.3269804$ MeV fm.

Forward phases were obtained from the variable-phase equation
\cite{Babikov1967,Calogero1967}
\begin{multline}
 \frac{d\delta(E,r)}{dr}=-\frac{2\mu}{\hbar^2 k}V(r)\\
 {}\times\left[\cos\delta(E,r)\,\hat j_1(kr)
 -\sin\delta(E,r)\,\hat n_1(kr)\right]^2,
 \label{eq:variable-phase}
\end{multline}
where $k=\sqrt{2\mu E_{\rm cm}}/\hbar$, and
$\hat j_1(x)=xj_1(x)$ and $\hat n_1(x)=xn_1(x)$ are the regular and
irregular Riccati--Bessel functions. Integration proceeded from
$r_{\min}=0.01$ fm to
$r_{\max}=14$ fm with fourth-order Runge--Kutta and a reference step
$dr=0.01$ fm, with $\delta(E,r_{\min})=0$ imposed at the inner boundary.
For $\ell=1$ and a potential finite at the origin,
regularity gives $\delta(E,r)=O(r^5)$ near the
origin. Initializing the phase at $0.01$ fm
therefore introduces an error of order
$O(r_{\min}^5)$ in the initial phase;
$r_{\min}$ was not varied separately.
The radial step and upper integration limit were varied to check
numerical stability. Appendix~\ref{app:numerical-checks} gives the
convergence results.

We represent the local interaction by a finite Gaussian expansion,
\begin{equation}
 V(r)=\sum_{m=1}^{M}c_m
 \exp\left[-\frac{(r-R_m)^2}{2\sigma^2}\right],
 \label{eq:gaussian-potential}
\end{equation}
where $c_m$, $R_m$, and $\sigma$ are the coefficients, radial centers,
and common width. The reference expansion uses $M=4$ with fixed centers
$R_m=(0.25,1.8333,3.4167,5.00)$ fm and $\sigma=1.5833$ fm. The resulting
overlap provides a smooth potential with four adjustable coefficients.
Calculations with $M=3$, 5, and 10 examine the effect of expansion size.

\subsection{Potential reconstruction}
\label{sec:method-input-validation}

Only the coefficients $c_m$ were fitted, with bounds of $\pm200$ MeV.
The fixed Gaussian basis provides smoothness without a separate penalty.
Gaussian potentials combined with variable-phase calculations have
previously been used for $n+\alpha$ and related systems
\cite{Kumar2022Gaussian,Sastri2022InverseNN,Khachi2024InverseAlpha}. For the data
$S$-matrix elements $S_i^{\rm data}=\exp(2i\delta_i^{\rm data})$, the objective
was the stacked real and imaginary residual
\begin{equation}
 \boldsymbol{r}(\boldsymbol{c})=
 \begin{pmatrix}
 \operatorname{Re}[S_i(\boldsymbol{c})-S_i^{\rm data}]\\
 \operatorname{Im}[S_i(\boldsymbol{c})-S_i^{\rm data}]
 \end{pmatrix}_{i=1}^{N}.
 \label{eq:complex-residual}
\end{equation}
Simultaneous integration of the phase equation and its coefficient
derivatives provides an analytic Jacobian. With
$g_m(r)=\exp[-(r-R_m)^2/(2\sigma^2)]$,
$Q=\cos\delta\,\hat j_1-\sin\delta\,\hat n_1$, and
$T=-\sin\delta\,\hat j_1-\cos\delta\,\hat n_1$, the propagated
derivatives $u_m=\partial\delta/\partial c_m$ obey
\begin{equation}
 \frac{du_m}{dr}=-\frac{2\mu}{\hbar^2k}
 \left[g_m Q^2+2VQT u_m\right],\qquad u_m(r_{\min})=0,
 \label{eq:coefficient-jacobian}
\end{equation}
and $\partial S/\partial c_m=2iS u_m$.
Central finite differences verified the analytic Jacobian
(Appendix~\ref{app:numerical-checks}). Its singular-value decomposition
is used to assess local conditioning in Sec.~\ref{sec:identifiability}.
The trust-region reflective algorithm minimized the residual along
the continuation path
\begin{equation}
 S_i^{(\lambda)}=\exp[i\lambda\Phi_i],\qquad
 \Phi_i=\operatorname{unwrap}(\arg S_i^{\rm data}),
 \label{eq:homotopy}
\end{equation}
with $\lambda$ advanced from 0 to 1. The continuation and optimizer
settings are given in Appendix~\ref{app:numerical-checks}.

Separate fits to the M\&W and H\&B analyses yielded the reference
potentials listed in Table~\ref{tab:baseline-coefficients}. Their
coefficients were held fixed in the subsequent forward calculations.

\begin{table}[t]
 \caption{Coefficients (MeV) of the reference $M=4$ channel-specific
 local-equivalent potentials in Eq.~\eqref{eq:gaussian-potential}.}
 \label{tab:baseline-coefficients}
 \scriptsize
 \begin{ruledtabular}
 \begin{tabular}{lrrrr}
 Data analysis & $c_1$ & $c_2$ & $c_3$ & $c_4$ \\
 \hline
 M\&W & $-26.0044$ & $-13.9215$ & $4.9769$ & $-0.5786$ \\
 H\&B & $-61.7800$ & $11.0191$ & $-4.5586$ & $1.2119$ \\
 \end{tabular}
 \end{ruledtabular}
\end{table}

\begin{figure*}[t]
  \centering
  \includegraphics[width=0.95\textwidth]{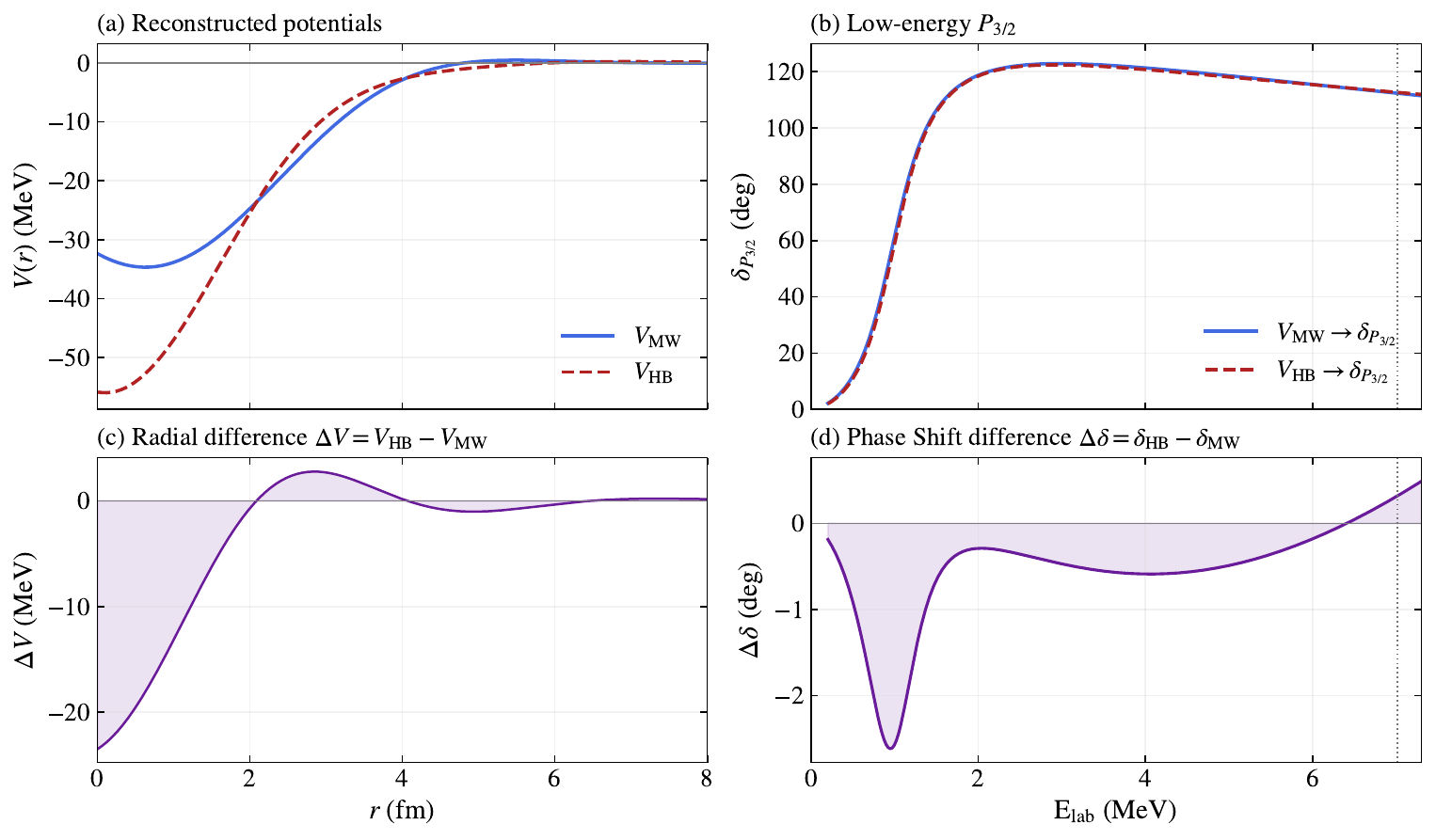}
  \caption{Comparison of the channel-specific local-equivalent
  reconstructions. (a) Potentials obtained from the M\&W and H\&B
  $P_{3/2}$ analyses. (b) Their calculated low-energy phase shifts,
  which closely track one another across the M\&W energy range, with the
  dotted line marking its upper limit at $7.013$ MeV. (c) Radial
  difference $\Delta V=V_{\rm HB}(r)-V_{\rm MW}(r)$. (d) Circular angular
  difference $\Delta\delta=\delta_{\rm HB}-\delta_{\rm MW}$ in degrees.}
  \label{fig:potentials}
\end{figure*}

Because phases are defined modulo $\pi$, pointwise errors were evaluated
with the circular residual
\begin{equation}
 \Delta\delta_i=\frac{1}{2}\arg\left\{
 \exp\left[2i(\delta_i^{\rm model}-\delta_i^{\rm data})\right]
 \right\}.
 \label{eq:circular-residual}
\end{equation}
We report the root-mean-square and maximum absolute circular errors
and the rms distance between $S_i^{\rm model}$ and
$\exp(2i\delta_i^{\rm data})$. Above 22.20 MeV, this distance compares
only the phases. Each potential satisfying
the stated criteria was also inserted into an independent
finite-difference Hamiltonian on
$0<r<24$ fm with $dr=0.005$ fm to check for negative-energy $P$-wave
states. Dirichlet boundary conditions and the centered three-point
kinetic-energy stencil give a real symmetric tridiagonal matrix, whose
negative eigenvalues were obtained by direct tridiagonal diagonalization.
This spectral check was applied to every radial intervention used
below.

\subsection{Radial perturbations and resonance sensitivity}
\label{sec:method-sensitivity}

All radial diagnostics were forward calculations performed after both
potentials had been fixed. Smooth hybrid potentials were constructed
as
\begin{align}
 V_{A|B}(r;r_c)&=g_{\rm in}(r;r_c)V_A(r)\nonumber\\
 &\quad+[1-g_{\rm in}(r;r_c)]V_B(r),\\
 g_{\rm in}(r;r_c)&=\frac{1}{2}
 \left[1-\tanh\frac{r-r_c}{w}\right],
 \label{eq:hybrid-potential}
\end{align}
with $w=0.10$ fm and
$r_c=0.5,1.0,\ldots,4.0$ fm.  Both assignments of the inner and outer
potentials were propagated.  The external positive structure of
$V_{\rm MW}$ was tested separately by multiplying the potential by
$1-g_{\rm bump}(r)$, where
\begin{equation}
 g_{\rm bump}(r)=\frac{1}{2}\left[
 \tanh\frac{r-r_L}{w}-\tanh\frac{r-r_R}{w}\right],
 \label{eq:bump-window}
\end{equation}
with the zero crossings of the refitted M\&W potential,
$r_L=4.8007$ fm and $r_R=7.3680$ fm.
Phase changes from these interventions were evaluated with
Eq.~\eqref{eq:circular-residual}.

Gaussian-probe sensitivity was measured by adding and subtracting a
radially smeared perturbation centered at $r_0$,
\begin{align}
 \Delta V_{r_0}(r)=A\exp\left[-\frac{(r-r_0)^2}{2\sigma_r^2}\right],
 \label{eq:local-probe}\\
 K(E,r_0)=\frac{\delta_{+}(E)-\delta_{-}(E)}{2A},
 \label{eq:sensitivity-kernel}
\end{align}
where the numerator is evaluated circularly. The reference calculation
used $A=1$ MeV, $\sigma_r=0.20$ fm, and
$r_0=0.25,0.50,\ldots,5.50$ fm.  Repeating the calculation with
$A=0.5$ and 2 MeV tested the finite-difference regime. Relative to the
$A=1$ MeV kernels, the largest stored Frobenius differences over the
energy groups were 1.88\% and 6.87\%, respectively. The quantity
$K(E,r_0)$ measures the finite difference along the specified Gaussian
perturbation. The integrated measures use $|K|$ or $K^2$. For the width control, the Gaussian
area was held fixed by using
\begin{equation}
 A(\sigma_r)=A_{\rm ref}\frac{\sigma_{\rm ref}}{\sigma_r},
 \qquad A_{\rm ref}=1~\mathrm{MeV},\quad
 \sigma_{\rm ref}=0.20~\mathrm{fm},
 \label{eq:equal-area-probe}
\end{equation}
for $\sigma_r=0.15$, 0.20, and 0.30 fm. Thus the peak amplitudes were
1.333, 1.000, and 0.667 MeV, respectively.

\begin{figure*}[htpb]
  \centering
  \includegraphics[width=0.95\textwidth]{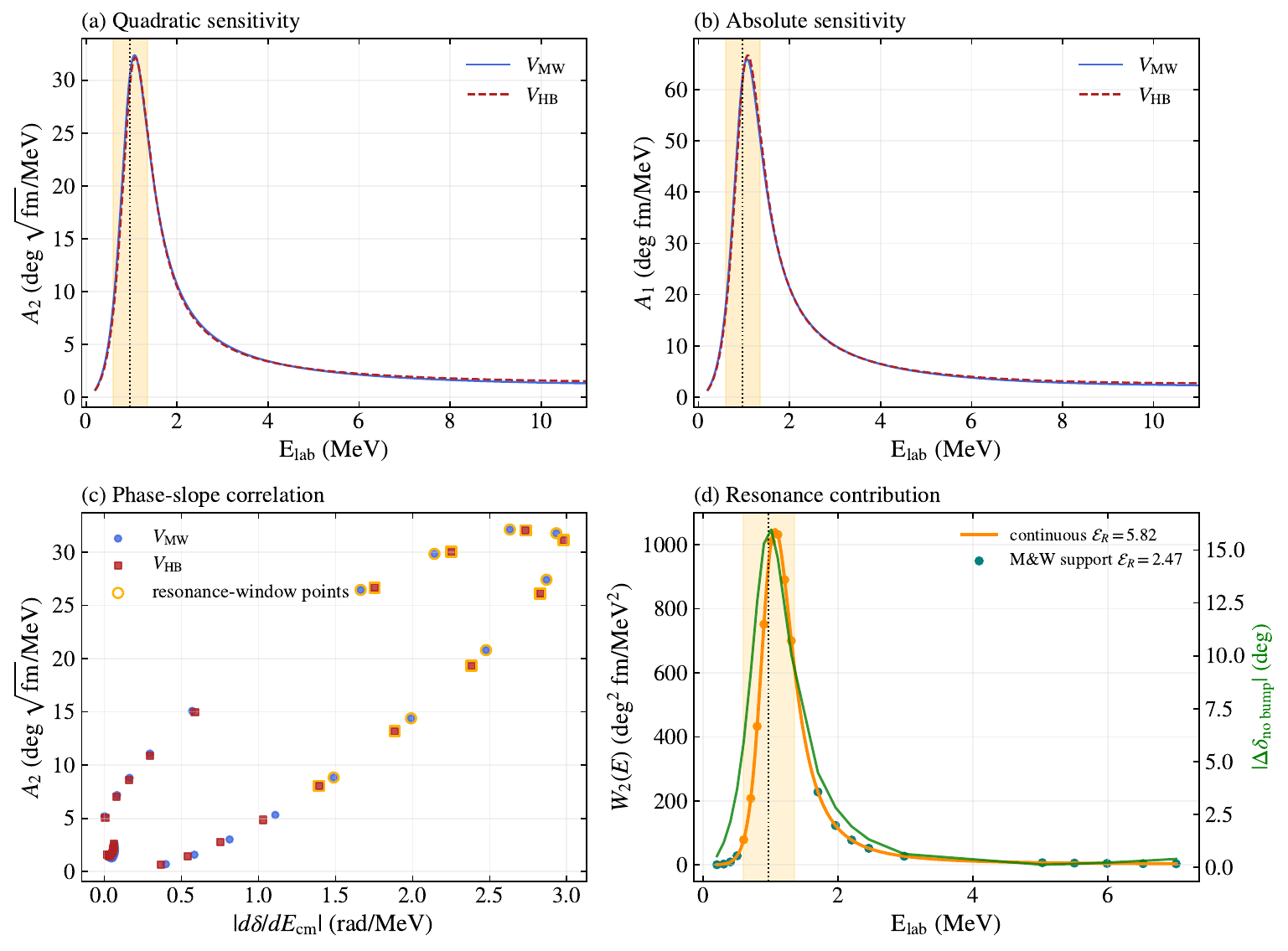}
  \caption{Energy-resolved Gaussian-probe response. Panels (a,b) show
  $A_2$ and $A_1$, panel (c) compares $A_2$ with the phase-shift slope,
  and panel (d) compares dense and discrete $W_2$ with the absolute phase
  change from suppressing the M\&W outer contribution (right axis).
  Solid blue and dashed red curves in (a,b) denote M\&W and H\&B.
  Orange outlines in (c) identify points within $W_R$. The shaded band
  marks $W_R$ and the dotted vertical line marks $E_\tau$.}
  \label{fig:resonance-sensitivity}
\end{figure*}

At fixed energy we defined
\begin{align}
 A_1(E)&=\int |K(E,r)|\,dr,\label{eq:A1}\\
 W_2(E)&=\int K(E,r)^2\,dr,\label{eq:W2}\\
 A_2(E)&=\sqrt{W_2(E)}.\label{eq:A2}
\end{align}
When phases are expressed in degrees, the units are
$[A_1]=\mathrm{deg\,fm/MeV}$,
$[W_2]=\mathrm{deg^2\,fm/MeV^2}$, and
$[A_2]=\mathrm{deg\sqrt{fm}/MeV}$.
$A_1$ and $A_2$ are the $L^1$ and $L^2$ norms of the Gaussian-probe
response over the chosen radial domain.
Composite trapezoidal quadrature on the stated $r_0$ grid was used for
all radial integrals in Eqs.~\eqref{eq:A1}--\eqref{eq:A2}.
Curves in the upper panels of
Fig.~\ref{fig:resonance-sensitivity} were recalculated on a dense grid
over $0.20\le E_{\rm lab}\le11.00$ MeV with a
0.01-MeV step, using the same radial probes and solver. Unless stated otherwise, radial integrals
refer to the declared probe domain $0.25\le r_0\le5.50$ fm. The probe-domain control extends the upper limit to 10 fm. Convergence
checks for these extended probes are given in Appendix~\ref{app:numerical-checks}.

Finally, the resonance window was defined independently of the kernel.
Forward phases were unwrapped on a 0.01-MeV laboratory-energy grid and
differentiated with second-order centered differences in the interior
and second-order one-sided differences at the grid boundaries. The
elastic single-channel time-delay diagnostic was then computed as
\begin{equation}
 \tau(E)=2\hbar\frac{d\delta}{dE_{\rm cm}}.
 \label{eq:time-delay}
\end{equation}
The resonance window $W_R$ is the full-width-at-half-maximum interval of
the M\&W time-delay peak within the search range
$0.5\le E_{\rm lab}\le3$ MeV, with linear interpolation locating the two
half-maximum crossings. M\&W points were classified as PRE,
RESONANCE, or POST relative to this window, while the 11 elastic H\&B
points from 8 to 22.20 MeV formed the higher-energy support.  If $N_R$ of the
$N_L$ low-energy points lie in the resonance window, their sampling
fraction, quadratic-weight fraction, and enrichment were defined as
\begin{equation}
 P_R=\frac{N_R}{N_L},\qquad
 F_R=\frac{\sum_{i\in R}W_2(E_i)}{\sum_{i\in L}W_2(E_i)},\qquad
 \mathcal E_R=\frac{F_R}{P_R}.
 \label{eq:resonance-enrichment}
\end{equation}
These definitions provide the sampling-weighted comparison in
Fig.~\ref{fig:resonance-sensitivity}. To remove dependence on the
nonuniform M\&W sampling, the continuous diagnostic uses
\begin{align}
 F_R^{\rm cont}&=
 \frac{\int_{W_R}W_2(E)\,dE}
 {\int_{0.202}^{7.013}W_2(E)\,dE},\\
 \mathcal E_R^{\rm cont}&=
 \frac{F_R^{\rm cont}}{(E_+-E_-)/(7.013-0.202)},
 \label{eq:continuous-enrichment}
\end{align}
with all energies in MeV LAB. The probe-domain and equal-area width
controls keep the reference coefficients fixed. For each $M=3,4,5$
representation, the centers are uniformly spaced between 0.25 and
5.00 fm and the width equals that spacing. The fits start from zero
coefficients and use the same solver, continuation, bounds and residual.
Acceptance requires reaching $\lambda=1$, circular RMSE $\le2^\circ$,
maximum residual $\le5^\circ$, no negative-energy $P$-wave state, and no
active coefficient bound. Appendix~\ref{app:M10-provenance} gives the
protocol for the separate ten-term test.

\begin{figure}[!t]
  \centering
  \includegraphics[width=\columnwidth]{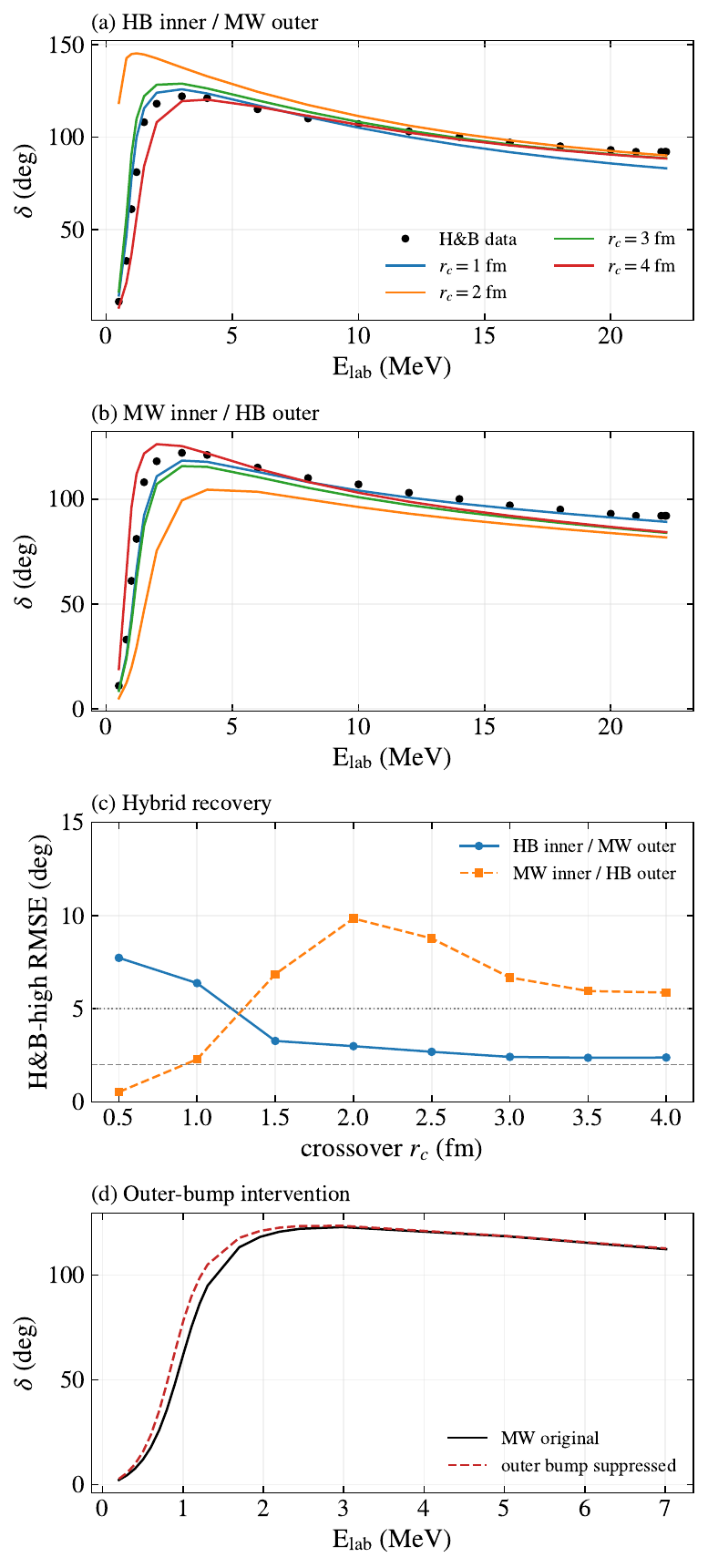}
  \caption{Radial intervention tests. Panels (a,b) give phase shifts for
  the two hybrid directions, panel (c) their H\&B high-energy circular
  RMSE, and panel (d) the response to suppressing the weak repulsive outer contribution of the M\&W potential.
  Complete recovery requires RMSE $\leq2^\circ$ and maximum residual
  $\leq5^\circ$; the horizontal lines mark the RMSE thresholds.}
  \label{fig:radial-interventions}
\end{figure}

% Figure~\ref{fig:resonance-sensitivity} shows the energy-resolved
% sensitivity and its resonance enhancement.

% =============================================================
%  VII.  DISCUSSION
% =============================================================
\section{Results and discussion}
\label{sec:discussion}

\subsection{Gaussian potentials and scattering phase shifts}
\label{sec:dataset-dependence}

Both Gaussian potentials reproduce the rapid phase evolution near the
low-energy $P_{3/2}$ resonance (Fig.~\ref{fig:phase-shifts-context}).
The circular RMSEs over the respective fitting intervals are
$1.074^\circ$ for M\&W and $1.028^\circ$ for H\&B. The M\&W potential
extrapolates to the elastic H\&B points at 8--22.20 MeV with an RMSE of
$7.813^\circ$, while the H\&B potential reproduces the M\&W phase shifts
with an RMSE of $1.656^\circ$. This asymmetry suggests that the additional
H\&B energies constrain the reconstruction. The two published analyses
are compared across their energy ranges as historical phase-shift
analyses, whose data are not treated as statistically independent
training and test samples. Above 22.20 MeV, the displayed points have
reported inelasticity below unity and serve only as phase comparisons.

At their minima, the M\&W and H\&B potentials reach approximately
$-34.7$ MeV at $0.63$ fm and $-55.9$ MeV at $0.11$ fm, respectively
(Fig.~\ref{fig:potentials}). The maximum pointwise difference is about
23.4 MeV. Both potentials give similar phase shifts in the common
low-energy region, consistent with the limitations of finite scattering
data for reconstructing radial interactions
\cite{PearceSwan1966,SamsonovStancu2002}.

\subsection{Influence of radial potential modifications}

Hybrid potentials defined by Eq.~\eqref{eq:hybrid-potential} probe how
changes in the radial profile affect the elastic H\&B phases at
8--22.20 MeV. Combining the M\&W interior with the H\&B exterior gives
an RMSE of $0.53^\circ$ at $r_c=0.5$ fm, rising to $2.28^\circ$ and
$6.85^\circ$ at 1.0 and 1.5 fm, respectively
[Fig.~\ref{fig:radial-interventions}(a--c)]. For the opposite assignment,
the smallest sampled RMSE is $2.37^\circ$ at $r_c=3.5$ fm. These
combinations demonstrate the effect of exchanging extended portions of
the two profiles. The result is specific to the tested hybrids and
leaves the attribution to individual radial intervals open.

Suppressing the weak repulsive outer contribution of the M\&W potential
between 4.80 and 7.37 fm produces a circular rms phase change of
$7.65^\circ$, with a maximum of $15.97^\circ$ at $E_{\rm lab}=1.008$ MeV
[Fig.~\ref{fig:radial-interventions}(d)]. That maximum lies in the
resonance region examined below.

\subsection{Sensitivity in the resonance region}

For both reference potentials, the Gaussian-probe response norms
$A_1(E)$ ($L^1$) and $A_2(E)$ ($L^2$) peak near $E_{\rm lab}=1.1$ MeV
despite the different radial profiles
[Fig.~\ref{fig:resonance-sensitivity}(a,b)]. The peak $A_2$ is about
$32\,\mathrm{deg}\sqrt{\mathrm{fm}}/\mathrm{MeV}$ in both cases.
The M\&W Wigner--Smith time-delay curve peaks at $E_{\rm lab}=0.970$ MeV
and has a half-maximum interval of 0.597--1.348 MeV in the laboratory
frame. Both sensitivity measures peak within this interval, so the
enhancement is present with either radial norm.

Over the M\&W energy points, the Pearson and Spearman correlations
of $A_2$ with $|d\delta/dE_{\rm cm}|$ are 0.877 and 0.758
for the M\&W potential and 0.886 and 0.761 for the H\&B potential
[Fig.~\ref{fig:resonance-sensitivity}(c)]. Excluding the points within
the resonance window reduces these pairs to 0.150 and 0.178, and 0.170
and 0.231, respectively. The association thus depends strongly on the
resonant points. Time delay measures an energy derivative at fixed
potential, while the probe sensitivity measures the response to a
potential variation at fixed energy. Their agreement is an internal
comparison between diagnostics of the same scattering models
\cite{Lemes2014,Wigner1955,Smith1960,HoopHale2011}.

For the M\&W potential, the continuous resonance sensitivity
enhancement is $\mathcal E_R^{\rm cont}=5.819$. On average, $W_2$ within
the resonance window is 5.8 times its average over the fitted M\&W
energy interval. The value on the 22 discrete M\&W points is 2.47 and
reflects their sampling [Fig.~\ref{fig:resonance-sensitivity}(d)].
The continuous value depends on the energy interval, window, probe
specification, and radial domain.

\subsection{Dependence on the Gaussian representation}

\begin{figure*}[!t]
  \centering
  \includegraphics[width=0.95\textwidth]{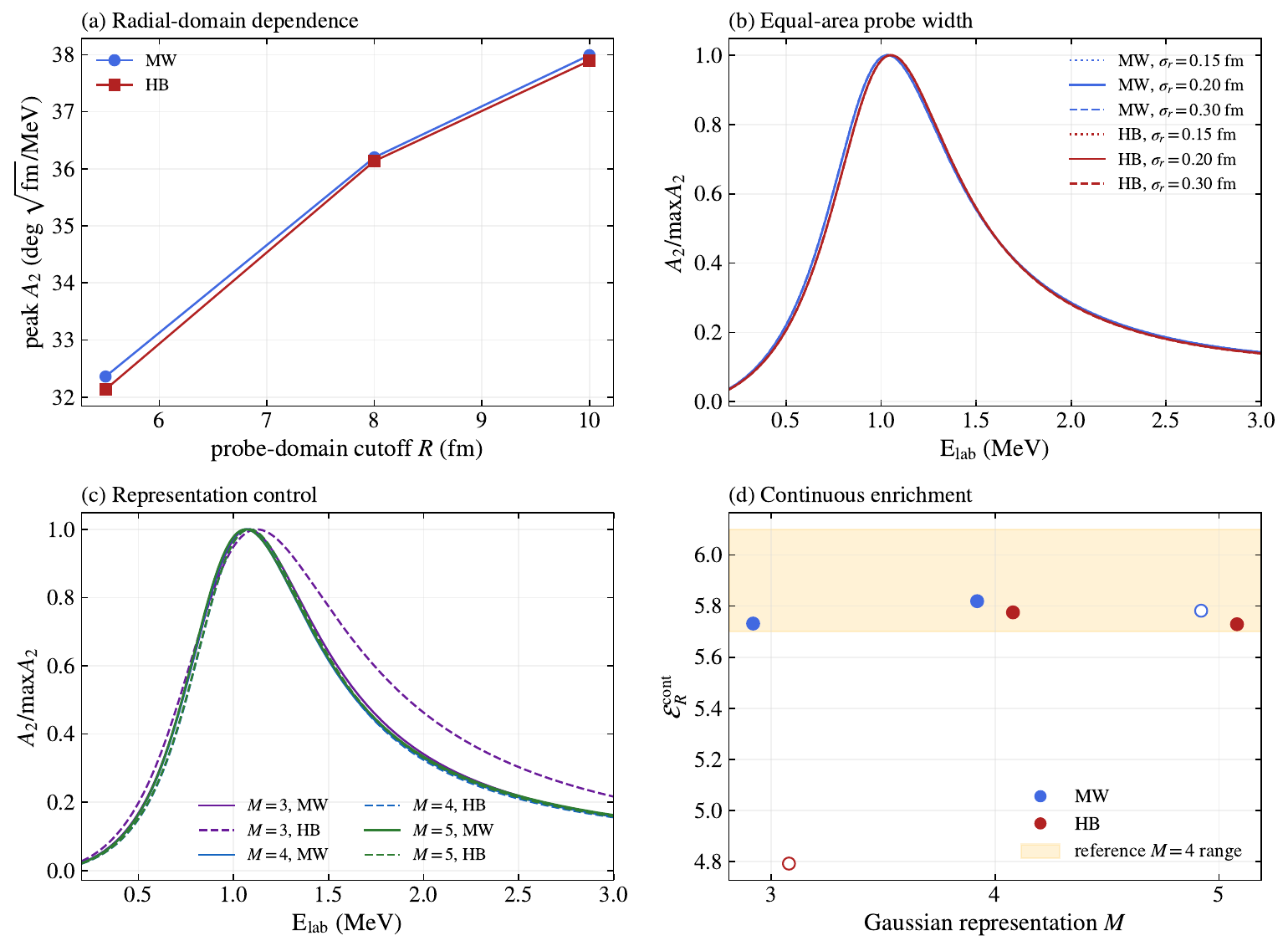}
  \caption{Dependence on the probe parameters and Gaussian representation.
  Panels (a,b) vary the probe cutoff and
  equal-area width, while panels (c,d) compare normalized response
  profiles and continuous enrichments for $M=3,4,5$. Filled markers denote fits
  satisfying the stated criteria, while open markers denote fits that do not.
  The band gives the 5.7--6.1 reference range.}
  \label{fig:sensitivity-robustness}
\end{figure*}

\begin{table}[ht]
 \caption{Numerical and spectral checks for the representation tests.
 All calculations reached $\lambda=1$. The final column lists active
 bound, number of negative-energy $P$-wave states, and acceptance.}
 \label{tab:representation-acceptance}
 \scriptsize
 \begin{ruledtabular}
 \begin{tabular}{ccccc}
 $M$ & Analysis & RMSE (deg) & Max. (deg) & Bound/states/accepted \\
 \hline
 3 & M\&W & 1.299 & 4.242 & no/0/yes \\
 3 & H\&B & 6.299 & 9.688 & no/0/no  \\
 4 & M\&W & 1.074 & 3.672 & no/0/yes \\
 4 & H\&B & 1.028 & 2.913 & no/0/yes \\
 5 & M\&W & 1.073 & 3.671 & yes/0/no \\
 5 & H\&B & 1.040 & 2.746 & no/0/yes \\
 \end{tabular}
 \end{ruledtabular}
\end{table}

Table~\ref{tab:representation-acceptance} compares the three-, four-,
and five-term fits. Three terms satisfy the acceptance criteria for
M\&W, but give a circular RMSE of $6.299^\circ$ for the extended H\&B
data. Five terms reproduce both phase-shift analyses with errors close
to those of the four-term fits, but the five-term M\&W fit reaches a
coefficient bound. Four terms satisfy the adopted criteria for both
analyses. Appendix~\ref{app:representation-controls} lists the
coefficients.

Extending the radial probe domain from 5.5 to 10 fm raises the peak
$A_2$ from about 32 to 38 $\mathrm{deg}\sqrt{\mathrm{fm}}/\mathrm{MeV}$
for both reference potentials with $\sigma_r=0.20$ fm
[Fig.~\ref{fig:sensitivity-robustness}(a)]. With the probe area held
fixed, varying the width from 0.15 to 0.30 fm changes the normalized
profile near resonance at the sub-percent level. The $M=3,4,5$ profiles
all peak within the resonance window, including those that fail the
acceptance criteria. For $M=4$, continuous enhancement spans 5.7--6.1
under the radial-domain and width controls. The normalized energy
profile varies less across these tests than the absolute sensitivity
and reconstructed radial profiles \cite{AwasthiSastri2024}.

Appendix~\ref{app:M10-provenance} documents a ten-term M\&W test.
Along the late optimization sequence the potential continues to vary,
while the phase-shift RMSE and normalized sensitivity profile change
little. The optimization reached its evaluation limit, so its iterates
illustrate weak constraints within this basis.

Other phenomenological reconstructions use local Gaussians, parametrized
nucleon--$\alpha$ interactions, and physics-informed neural networks
\cite{Kumar2022Gaussian,Kumar2025NucleonAlpha,Awasthi2026}. The radial
profiles in these studies depend on the data, representations, and
objectives adopted in each reconstruction.

\subsection{Numerical conditioning and energy-range dependence}
\label{sec:identifiability}

The residual Jacobian provides a local characterization of the
reconstruction. Its singular-value decomposition $J=U\Sigma V^\top$,
where $J=\partial[\operatorname{Re}S;\operatorname{Im}S]/\partial\mathbf c$
at the fitted energies, quantifies the first-order phase response to
unit coefficient displacements along the right-singular vectors
$\mathbf v_k$. A small singular value corresponds to a weak response
along the radial profile
$\delta V_k(r)=\sum_i(\mathbf v_k)_i\,g_i(r)$.

\begin{figure}[htpb]
  \centering
  \includegraphics[width=\columnwidth]{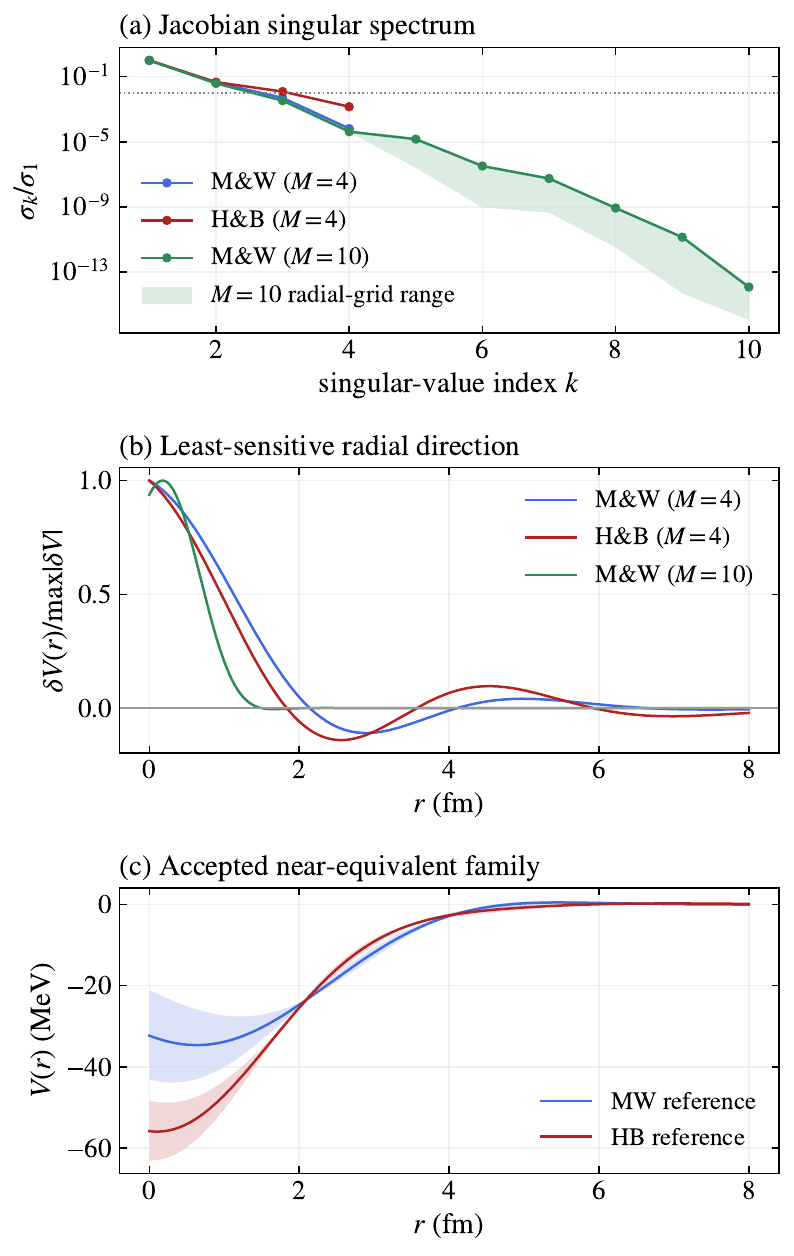}
\caption{Local conditioning of the inverse reconstruction. (a) Singular-value
spectra of the residual Jacobian, normalized to the largest singular value for
each case. The dotted line is $1\%$ of the largest singular value, and the green
band spans $dr=0.01$, 0.005, and 0.0025 fm for $M=10$. (b) Radial form of the
least-sensitive right-singular direction, constructed from the corresponding
Gaussian basis and normalized to unit maximum magnitude. (c) Accepted
near-equivalent family obtained by displacing each converged $M=4$ reference
along its least-sensitive direction under the acceptance criteria
(circular RMSE $\le2^\circ$, maximum residual $\le5^\circ$, no negative-energy
$P$-wave state, no active bound); shaded bands span the accepted family.}
\label{fig:identifiability}
\end{figure}

\begin{table*}[t]
 \caption{Energy-range comparison. Circular RMSEs are given in degrees.
 The final column is the circular RMSE
 on the elastic H\&B points at $8$--$22.20$ MeV, which are in the fitting
 interval only for the full H\&B reconstruction.
 $N_{\mathrm{weak}}$ counts singular values below $1\%$ of the largest
 singular value.}
 \label{tab:hb-truncation}
 \scriptsize
 \begin{ruledtabular}
 \begin{tabular}{lcccccc}
 Fit & $E_{\rm lab}$ (MeV) & Pts. & Fit RMSE & $\sigma_1/\sigma_{\min}$ & $N_{\mathrm{weak}}$ & 8--22.20 MeV \\
 \hline
 M\&W          & 0.202--7.013 & 22 & 1.074 & $1.6\times10^{4}$ & 2 & 7.813 \\
 H\&B (full)   & 0.50--22.20  & 20 & 1.028 & $7.1\times10^{2}$ & 1 & 0.500 \\
 H\&B (trunc.) & 0.50--7.013  & 9  & 1.426 & $1.7\times10^{4}$ & 2 & 2.641 \\
 \end{tabular}
 \end{ruledtabular}
\end{table*}

For $M=4$, the condition numbers are $1.6\times10^4$ for M\&W and
$7.1\times10^2$ for H\&B [Fig.~\ref{fig:identifiability}(a)]. Refitting
H\&B with the same pipeline restricted to $E_{\rm lab}\le7.013$ MeV
increases its condition number to $1.7\times10^4$, more than one order
of magnitude above the full H\&B value and close to the M\&W result.
The short-interval fits each have two singular values below $1\%$ of
their largest value, compared with one for full H\&B. The RMSE on the
8--22.20 MeV H\&B points rises from $0.500^\circ$ in sample to
$2.641^\circ$ when those points are withheld
(Table~\ref{tab:hb-truncation}). The two H\&B potentials differ by up
to 6.5 MeV. In this basis, the extended energy coverage improves the
conditioning and the description of the higher-energy phases. The
larger M\&W extrapolation error of $7.813^\circ$ also shows differences
between the two analyses at comparable energy cutoffs.

In both reference fits, the least-sensitive radial directions are
concentrated mainly at $r\lesssim2$ fm, where the two potentials differ
most [Fig.~\ref{fig:identifiability}(b)]. In their common $M=4$ basis,
the coefficient difference has norm 44.7 MeV and projects almost
entirely onto the two weakest directions for either Jacobian. The
weakest direction alone accounts for $99.96\%$ of its squared norm
using the M\&W Jacobian and $97.9\%$ using the H\&B Jacobian.
The corresponding linearized residual satisfies
$\|J\Delta\mathbf c\|/(\sigma_1\|\Delta\mathbf c\|)\approx2\times10^{-3}$.
These projections characterize the fitted minima in the adopted basis.

To examine finite displacements, we evaluated
$\mathbf c(t)=\mathbf c_0+t\mathbf v_{\min}$ from each converged
reference and retained potentials that meet the phase-shift acceptance
tolerances and the spectral and coefficient-bound checks
[Fig.~\ref{fig:identifiability}(c)]. The accepted M\&W interval is
$[-19.8,20.8]$ MeV, with radial variation of 7.1 MeV rms and up to
22.0 MeV pointwise, while the circular RMSE increases from
$1.07^\circ$ to the $2^\circ$ boundary. For H\&B the interval is
$[-17.7,16.9]$ MeV and the rms spread is 4.4 MeV. These accepted
near-equivalent potentials illustrate how much the radial profiles can
vary along the tested directions while reproducing the fitted phases
within the prescribed tolerances.

\section{Conclusions}
\label{sec:conclusions}

Local potentials for the resonant $P_{3/2}$ channel of neutron--alpha
scattering were reconstructed from published phase shifts using finite
Gaussian expansions and the variable-phase method. A four-term
expansion reproduces the Morgan--Walter and Hoop--Barschall analyses
with circular RMSEs of $1.074^\circ$ and $1.028^\circ$, respectively.
Both potentials describe the low-energy phase evolution similarly
despite differences in their radial profiles. The extended H\&B
energy interval improves the conditioning of the reconstruction and
its description of the higher-energy phases.

Both potentials show enhanced phase-shift sensitivity to localized
Gaussian perturbations near the resonance, where the Wigner--Smith
time delay indicates rapid phase evolution. The normalized sensitivity
profile remains stable under the tested variations in the Gaussian
representation, probe width, and radial domain. Absolute response
magnitudes and radial potential profiles vary more across these tests.

Singular-value analysis identifies combinations of Gaussian coefficients
to which the fitted phase shifts are weakly sensitive. Displacements
along these directions give differing radial interactions that satisfy
the same phase-shift tolerances. Finite Gaussian expansions thus provide
a phenomenological description of resonant neutron--alpha scattering
and a means to assess the sensitivity of its phase shifts to changes
in the radial potential.
The resonant energy dependence is therefore
more robustly constrained by the elastic
phase shifts than the interior geometry
of the reconstructed interaction.

\section*{Data and code availability}
The phase-shift tables, source code, and machine-readable data supporting
the figures and numerical results are available from the corresponding
author upon reasonable request.

\appendix
\section{Numerical implementation and convergence checks}
\label{app:numerical-checks}

We checked radial discretization by comparing steps of 0.01 and 0.005 fm.
With the coefficients held fixed, extending the integration limit from
14 to 16 fm changes the phases over the respective fitted energy
intervals by at most $2.68\times10^{-7}$ degree for M\&W and
$5.24\times10^{-7}$ degree for H\&B. The inner boundary was fixed at
$r_{\min}=0.01$ fm. For the probes extended to 10 fm, the relative
Frobenius differences between the 14- and 16-fm calculations are
$2.52\times10^{-9}$ for M\&W and $5.30\times10^{-9}$ for H\&B.
The reported curves use the 14-fm limit.

Central finite differences over several coefficient steps verified the
analytic residual Jacobian at the $M=4$ references. The smallest global
relative Frobenius differences were $4.31\times10^{-10}$ for M\&W and
$4.43\times10^{-10}$ for H\&B.

Trust-region reflective least squares used
$\mathtt{ftol}=\mathtt{xtol}=\mathtt{gtol}=10^{-10}$ and at most 5000
function evaluations per optimization. The continuation advanced
$\lambda$ in increments of 0.1. A step was accepted when the optimizer
reported success and the coefficients were finite. Upon failure the
increment was halved, with a prescribed minimum of 0.025.

\section{Gaussian expansion coefficients}
\label{app:representation-controls}

Calculations with $M=3,4,5$ in Fig.~\ref{fig:sensitivity-robustness}
used the same construction as the reference representation. For each
$M$, the centers are
\begin{align}
 d_M&=\frac{4.75~\mathrm{fm}}{M-1},\nonumber\\
 R_m&=0.25~\mathrm{fm}+(m-1)d_M,\qquad \sigma=d_M,
 \label{eq:representation-control-basis}
\end{align}
for $m=1,\ldots,M$. Thus the common widths are 2.3750, 1.5833,
and 1.1875 fm for $M=3,4,5$, respectively. Each M\&W and H\&B calculation
started from zero coefficients and used the same variable-phase solver,
continuation procedure, coefficient interval, and residual defined in
Sec.~\ref{sec:methodology}. Table~\ref{tab:representation-coefficients} lists the coefficient
vectors. Table~\ref{tab:representation-acceptance} gives their errors
and acceptance checks.

\begin{table}[ht]
 \caption{Gaussian coefficient vectors (MeV) for the representation
 tests, ordered as $(c_1,\ldots,c_M)$.}
 \label{tab:representation-coefficients}
 \scriptsize
 \begin{ruledtabular}
 \begin{tabular}{ccl}
 $M$ & Analysis & $(c_1,\ldots,c_M)$ \\
 \hline
 3 & M\&W & $(-47.4626,\ 13.7907,\ -1.8342)$ \\
 3 & H\&B & $(-55.5988,\ 19.5475,\ -3.4848)$ \\
 4 & M\&W & $(-26.0044,\ -13.9215,\ 4.9769,\ -0.5786)$ \\
 4 & H\&B & $(-61.7800,\ 11.0191,\ -4.5586,\ 1.2119)$ \\
 5 & M\&W & $(200.0000,\ -136.3860,\ 32.2267,\ -4.4491,\ 0.3242)$ \\
 5 & H\&B & $(-14.8500,\ -35.5406,\ 13.4873,\ -7.4164,\ 2.0046)$ \\
 \end{tabular}
 \end{ruledtabular}
\end{table}

\section{Additional ten-term representation test}
\label{app:M10-provenance}

With $M=10$, the test uses the same Gaussian construction as
Eq.~\eqref{eq:representation-control-basis}, now with
\begin{equation}
 \begin{split}
 d_{10}=\sigma_{10}&=\frac{4.75}{9}=0.527777\ldots~\mathrm{fm},\\
 R_m&=0.25+(m-1)d_{10},\qquad m=1,\ldots,10.
 \end{split}
 \label{eq:M10-basis}
\end{equation}
The coefficient interval remained $[-200,200]$ MeV. The initial vector
in Table~\ref{tab:M10-coefficients}  was obtained by the stored bounded
linear least-squares projection of the fixed $M=4$ M\&W potential onto
this basis over 0--14 fm. Starting from that point, the ordinary M\&W
objective in Eq.~\eqref{eq:complex-residual} was minimized directly at
$\lambda=1$, without homotopy, using the same analytic Jacobian and the
TRF algorithm with unit parameter scaling,
$\mathtt{ftol}=\mathtt{xtol}=\mathtt{gtol}=10^{-10}$, and at most 5000
function evaluations. The run reached that evaluation limit rather
than a successful termination and is therefore used only as a stored
optimization sequence.

\begin{figure}[htpb]
  \centering
  \includegraphics[width=\columnwidth]{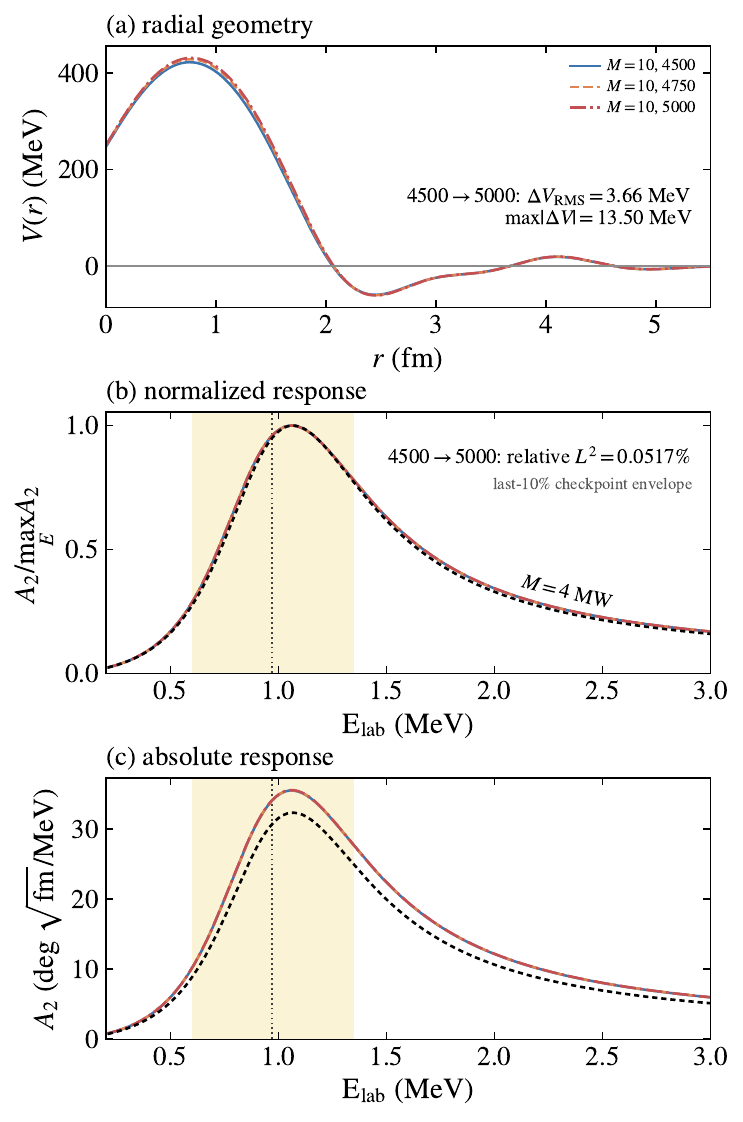}
  \caption{Same-data $M=10$ representation test using stored
  iterates from one M\&W optimization sequence, without refitting. (a) Radial
  potentials at 4500, 4750, and 5000 function evaluations. (b)
  Normalized $A_2(E)$ profiles for those iterates and the $M=4$
  M\&W reference. The light envelope covers the selected last-10\%
  checkpoints, the shading marks the independently defined time-delay
  window, and the vertical line marks its maximum. (c) Absolute
  $A_2(E)$ responses for the same cases. The iterates illustrate the late behavior of the optimization.}
  \label{fig:M10-nonidentifiability-response}
\end{figure}

We selected the displayed iterates by the last-10\% rule: 4500 marks the
beginning, 4750 the midpoint, and 5000 the end of the late weakly
constrained optimization interval. None has an active coefficient bound,
with minimum distances to $\pm200$ MeV of 5.537, 3.826, and 3.185 MeV,
respectively. The potential can nevertheless
exceed 400 MeV because overlapping Gaussian terms add coherently. The
three iterates have no negative-energy $P$-wave state and satisfy
the stored radial-grid checks. Their M\&W phase RMSEs are 1.073394,
1.073392, and 1.073391 degrees, respectively. The tabulated coefficient
vectors, together with Eq.~\eqref{eq:M10-basis}, reproduce the radial
curves in Fig.~\ref{fig:M10-nonidentifiability-response}.

\begin{table}[ht]
 \caption{Coefficients (MeV) of the projected initial point
 and displayed $M=10$ iterates.}
 \label{tab:M10-coefficients}
 \scriptsize
 \begin{ruledtabular}
 \begin{tabular}{crrrrr}
 Point & $c_1$ & $c_2$ & $c_3$ & $c_4$ & $c_5$ \\
 \hline
 Initial & $-32.3379$ & $2.5329$ & $-27.5189$ & $0.3069$ & $-16.7627$ \\
 4500 & $194.4629$ & $193.7208$ & $175.9301$ & $37.8337$ & $-163.7738$ \\
 4750 & $196.1743$ & $195.4083$ & $180.2291$ & $44.8055$ & $-172.9934$ \\
 5000 & $196.8153$ & $196.0518$ & $182.3354$ & $49.7249$ & $-179.0776$ \\  
 \hline \\ 
  Point & $c_6$ & $c_7$ & $c_8$ & $c_9$ & $c_{10}$ \\
 \hline
 Initial & $1.6501$ & $-7.4488$ & $2.5287$ & $-2.1863$ & $1.3457$ \\
 4500 & $120.1455$ & $-117.4543$ & $97.1502$ & $-42.1696$ & $7.4086$ \\
 4750 & $127.2787$ & $-122.3617$ & $100.0258$ & $-43.2307$ & $7.5842$ \\
 5000 & $132.1842$ & $-126.1123$ & $102.4095$ & $-44.1408$ & $7.7368$ \\
 \end{tabular}
 \end{ruledtabular}
\end{table}

We evaluated the stored iterates using the reference probes
($A=1$ MeV, $\sigma_r=0.20$ fm), radial centers, energy grid, norm
definitions, and M\&W resonance window. Between 4500 and 5000 evaluations the M\&W
phase RMSE changes by $3.22\times10^{-6}$ degree. Over 0--14 fm the
potential changes by 3.659 MeV rms and up to 13.498 MeV pointwise.
On the stored 0.202--7.013 MeV laboratory grid, the relative discrete
$L^2$ difference in normalized $A_2$ is 0.0517\%, compared with
0.1933\% for absolute $A_2$. The absolute peak increases from 35.531
to $35.585\,\mathrm{deg}\sqrt{\mathrm{fm}}/\mathrm{MeV}$.
The three checkpoints peak at 1.06 MeV, compared with 1.07 MeV for
the $M=4$ M\&W reference on this grid. Their continuous enhancements
span 5.722--5.723, compared with 5.819 for the reference.

All three iterates underwent the phase and spectral checks.
Radial propagation was checked at $dr=0.005$ and 0.0025 fm.
For the $M=10$ residual Jacobian shown in
Fig.~\ref{fig:identifiability}(a), eight of the ten singular values are
below $1\%$ of the largest value for each tested radial step
(0.01, 0.005, and 0.0025 fm). The smallest singular values and the
condition number depend on the radial grid.

\begin{acknowledgments}
EO thanks the Funda\c{c}\~ao Cearense de Apoio ao Desenvolvimento Cient\'ifico e Tecnol\'ogico (FUNCAP), through grant BP6-0241-00335.01.00/25. 
\end{acknowledgments}
% =============================================================
%  BIBLIOGRAPHY
% =============================================================
\bibliographystyle{apsrev4-2}
\bibliography{references}

\end{document}